\pdfoutput=1
\documentclass[journal]{IEEEtran}
\usepackage{amsmath,amssymb,amsfonts}
\usepackage{graphicx}
\usepackage[nocompress]{cite}
\usepackage{tikz}
\usetikzlibrary{arrows.meta,positioning}
\usepackage{array}
\usepackage{microtype}

\newtheorem{theorem}{Theorem}
\newtheorem{lemma}{Lemma}
\newtheorem{proposition}{Proposition}
\newtheorem{corollary}{Corollary}
\newtheorem{remark}{Remark}

\newcommand{\bm}[1]{\boldsymbol{#1}}
\newcommand{\vecop}{\mathrm{vec}}
\newcommand{\tr}{\mathrm{tr}}
\newcommand{\E}{\mathbb{E}}
\newcommand{\NR}{\bar N_R}
\newcommand{\CN}{\mathcal{CN}}
\begin{document}
\title{\parbox{0.72\textwidth}{\centering\normalfont\footnotesize This work has been submitted to the IEEE for possible publication. Copyright may be transferred without notice, after which this version may no longer be accessible.}\\[4pt]
Quantum-Limited Polarimetric Detection of Fluctuating Targets Under Coherent-State Illumination}
\author{Salman~Liaquat,~\IEEEmembership{Senior Member,~IEEE}%
\thanks{The author is with the National University of Sciences and Technology (NUST), Islamabad 44000, Pakistan (e-mail: salmanliaquat@ieee.org).}}%
\markboth{Preprint submitted to IEEE Transactions on Radar Systems}{Liaquat: Quantum-Limited Polarimetric Detection of Fluctuating Targets}
\maketitle

\begin{abstract}
Quantum radar analyses of fluctuating targets commonly assume a scalar reflectivity and leave open how polarization diversity and polarization-time coding enter the quantum-limited detection problem. This article analyzes a monostatic radar that transmits coherent states with an arbitrary polarization-time code and observes a zero-mean Gaussian (Swerling~I) scattering matrix in isotropic thermal background. For known target covariance, orientation, and interpulse phases, detection reduces to discriminating two commuting multimode thermal states, and photon counting in the signal eigenmodes attains the Helstrom limit. Exact finite expressions are derived for the error probability and for the receiver operating characteristic with randomized thresholds. A total photon-count receiver that uses neither the orientation nor the interpulse phases approaches this limit asymptotically. The diversity order equals the rank of the signal covariance and is at most three for reciprocal targets. At high signal-to-noise ratio, photon counting requires $10\log_{10}[(1+N_B)\ln(1+1/N_B)]$~dB less signal than optimal heterodyne reception under the same illumination, where $N_B>0$ is the background photon number per mode. Orthogonal codes, including the Alamouti code, are asymptotically optimal for every full-rank target covariance. For one representative covariance and $N_B=0.1$, polarization diversity saves 10.6~dB relative to single-channel detection at a detection probability of 0.99 and a false-alarm probability of $10^{-6}$. These results are idealized benchmarks and imply neither an entanglement-assisted advantage nor a hardware performance prediction.
\end{abstract}


\section{Introduction}
\IEEEPARstart{P}{olarimetric} radar measures how a target transforms the polarization of an incident wave, and this information has long been used to improve target detection in noise and clutter \cite{Giuli1986,Novak1989,Novak1993,Hurtado2008,LeePottier2009}. For a fluctuating target, which is commonly described by the Swerling models \cite{Swerling1960}, the elements of the scattering matrix behave as partially correlated random variables. The polarization channels then provide diversity in the same sense as the spatial channels of statistical multiple-input multiple-output (MIMO) radar \cite{Fishler2006,DeMaio2007}. Instantaneous polarimetry measures the full matrix on a pulse-by-pulse basis by coordinating the two polarizations with the Alamouti code \cite{Alamouti1998} and Golay complementary waveforms \cite{Howard2007,Calderbank2006,Pezeshki2008} or, more recently, with Zak-OTFS waveforms \cite{Mehrotra2025}. Simpler architectures transmit one linear polarization, a circular polarization as in compact polarimetry \cite{Raney2007}, or simultaneous horizontal and vertical waves as in weather radar \cite{Doviak2000}.

Quantum radar asks whether quantum states of light and quantum measurements can improve detection beyond classical limits \cite{Shapiro2020,Karsa2024,Torrome2024}. Quantum illumination (QI) uses entangled signal and idler beams and, for a target of known reflectivity and phase in bright background, gains 6~dB in the error-probability exponent over the optimum coherent-state system \cite{Lloyd2008,Tan2008}. Structured QI receivers \cite{Guha2009,Zhuang2017PRL}, a microwave formulation \cite{Barzanjeh2015}, and microwave experiments \cite{Barzanjeh2020,Assouly2023,Luong2020} followed. Engineering studies have shown that such advantages are attainable only in narrow regimes and that fair classical comparisons require care \cite{Bischeltsrieder2024,Bischeltsrieder2025,Pavan2024}. Such comparisons rely on the Helstrom limit \cite{Helstrom1976} and the quantum Chernoff bound \cite{Audenaert2007,Pirandola2008,Weedbrook2012}.

\begin{table*}[t]
\centering
\caption{Relation to Prior Work}
\label{tab:lit}
\renewcommand{\arraystretch}{1.12}
\footnotesize
\begin{tabular}{>{\raggedright\arraybackslash}p{1.5cm}>{\raggedright\arraybackslash}p{3.3cm}>{\raggedright\arraybackslash}p{5.6cm}>{\raggedright\arraybackslash}p{5.8cm}}
\hline
Work & Signal or target model & Established result & Extension or difference in this article\\
\hline
\cite{Helstrom1969,Helstrom1970,Helstrom1976} & Random-phase signal or incoherent object & Commuting states and photon counting in suitable modes & Modes and weights from the scattering covariance and the code, asymptotic error laws\\
\cite{Tan2008,Guha2009} & Nonfluctuating, scalar & Quantum Chernoff bound, structured QI receivers & Fluctuating matrix target without entanglement\\
\cite{Zhuang2017PRA,Chen2023} & Fading, scalar & QI receivers, heterodyne benchmark in bright background & Finite background, $r$ correlated looks, optimal measurement for coherent-state illumination\\
\cite{Novak1989,Novak1993} & Gaussian polarimetric & Classical optimal and whitening detectors & Photon-counting counterpart and its error probability\\
\cite{Howard2007,Mehrotra2025} & Deterministic scattering matrix & Alamouti-coordinated waveforms for estimation & Detection criterion, all codes with a given Gram matrix\\
\cite{Fishler2006,DeMaio2007,Tarokh1998} & Classical looks or fading channels & Diversity order, rank and determinant criteria & Thermal photon statistics, reciprocity limit of three looks\\
\hline
\end{tabular}
\end{table*}

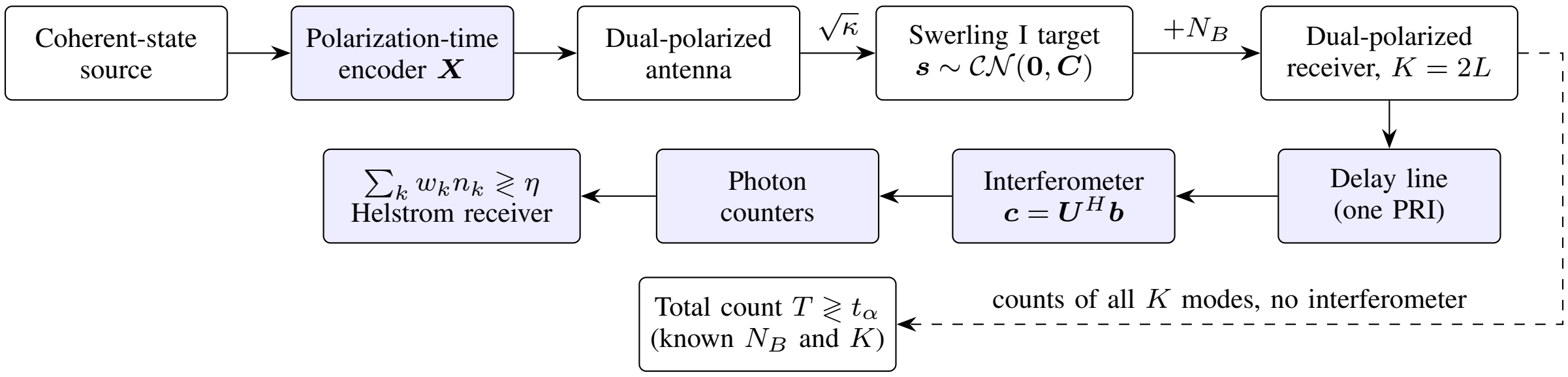
\begin{figure*}[t]
\centering
\begin{tikzpicture}[font=\footnotesize, >={Stealth[length=2mm]},
 box/.style={draw, rounded corners=2pt, align=center, minimum height=0.95cm, minimum width=2.25cm, inner sep=3pt, fill=white},
 hi/.style={box, fill=blue!7}]
\node[box] (src) at (0,0) {Coherent-state\\source};
\node[hi] (enc) at (2.9,0) {Polarization-time\\encoder $\bm X$};
\node[box] (ant) at (5.8,0) {Dual-polarized\\antenna};
\node[box, minimum width=2.6cm] (tgt) at (9.0,0) {Swerling I target\\$\bm s\sim\CN(\bm 0,\bm C)$};
\node[box, minimum width=2.6cm] (rx) at (12.9,0) {Dual-polarized\\receiver, $K=2L$};
\node[hi] (dl) at (12.9,-1.45) {Delay line\\(one PRI)};
\node[hi] (bs) at (9.6,-1.45) {Interferometer\\$\bm c=\bm U^H\bm b$};
\node[hi] (pc) at (6.6,-1.45) {Photon\\counters};
\node[hi, minimum width=2.6cm] (lr) at (3.4,-1.45) {$\sum_k w_kn_k\gtrless\eta$\\Helstrom receiver};
\node[box, minimum width=2.6cm] (tc) at (6.6,-2.75) {Total count $T\gtrless t_\alpha$\\(known $N_B$ and $K$)};
\draw[->] (src) -- (enc);
\draw[->] (enc) -- (ant);
\draw[->] (ant) -- node[above]{$\sqrt\kappa$} (tgt);
\draw[->] (tgt) -- node[above]{$+N_B$} (rx);
\draw[->] (rx) -- (dl);
\draw[->] (dl) -- (bs);
\draw[->] (bs) -- (pc);
\draw[->] (pc) -- (lr);
\draw[->, dashed] (rx.east) -- ++(0.45,0) |- node[pos=0.75, above]{counts of all $K$ modes, no interferometer} (tc.east);
\end{tikzpicture}
\caption{Coherent-state polarimetric radar model. The conditional Helstrom receiver (shaded path) combines the receive modes across pulses and polarizations and counts photons in the signal eigenmodes. The total-count receiver (dashed path) adds the counts of all receive modes. The delay equals one pulse repetition interval (PRI).}
\label{fig:system}
\end{figure*}
Several ingredients of the present problem are well established. A measurement in the common eigenbasis is optimal for commuting states \cite{Helstrom1976}. Helstrom showed that a coherent signal of random phase in thermal radiation is optimally detected by comparing a photon count with a threshold \cite{Helstrom1969} and that incoherent objects can be detected from the photon counts of commuting field modes \cite{Helstrom1970}. Zhuang \emph{et al.} showed that Rayleigh fading turns the exponential error decay of QI into an algebraic decay and reduces the entanglement advantage to a logarithmic factor relative to a heterodyne benchmark in bright background \cite{Zhuang2017PRA}. Chen and Zhuang extended correlation-to-displacement receivers to fading targets \cite{Chen2023}, and Neyman--Pearson versions of QI were developed in \cite{Zhuang2017JOSAB}. In classical coding theory, rank and determinant criteria govern diversity and coding gain \cite{Tarokh1998}, and orthogonal designs are standard \cite{Tarokh1999}.

These quantum analyses of fading targets assume one scalar reflectivity observed in one polarization, whereas the cited polarimetric detectors are classical. For a target described by its full scattering matrix and illuminated by coherent states, it remains to be determined what the Helstrom limit is, which receivers approach it when the orientation or the interpulse phases are unknown, and how the number of polarimetric looks and the polarization-time code affect it. This article addresses these questions for a zero-mean Gaussian target in isotropic thermal background. The contributions are as follows.
\begin{enumerate}
\item The target-averaged return for an arbitrary polarization-time code is shown to be a multimode thermal state, and the detection problem with known target parameters is reduced exactly to eigenmode photon counting with finite expressions for the Bayes error and the randomized Neyman--Pearson test (Lemma~\ref{lem:gauss} and Theorem~\ref{thm:opt}).
\item The optimum error for an unknown orientation or phase is bounded, and a total-count receiver is shown to be asymptotically optimal when the signal spectrum is invariant (Proposition~\ref{prop:count}).
\item The diversity order, the high signal-to-noise ratio (SNR) error law, and the asymptotic gain of photon counting over optimal heterodyne reception under the same illumination are derived (Theorems~\ref{thm:div} and~\ref{thm:gain}).
\item A code analysis based on the polarization Gram matrix separates diversity, coding gain, and peak photon number and states the conditions under which orthogonal codes are optimal (Proposition~\ref{prop:gram}, Lemma~\ref{lem:equiv}, and Theorem~\ref{thm:code}).
\end{enumerate}
Table~\ref{tab:lit} relates these results to prior work.

Section~II presents the theory, Section~III reports numerical results, and Section~IV concludes the article. Boldface lowercase and uppercase letters denote vectors and matrices. The superscripts $T$, $\ast$, and $H$ denote transpose, conjugate, and conjugate transpose, $\otimes$ is the Kronecker product, $\vecop(\cdot)$ stacks columns, and $\bm I_n$ is the $n\times n$ identity. The relations $\bm M\succeq\bm 0$ and $\bm M\succ\bm 0$ denote positive semidefinite and positive definite matrices, $\CN(\bm 0,\bm\Sigma)$ is the circularly symmetric complex Gaussian law, and $a\sim b$ means $a/b\to1$.

\section{System Model and Detection Theory}

\subsection{Polarimetric Signal Model}
Fig.~\ref{fig:system} shows the system. The transmitter emits coherent states in the horizontal (H) and vertical (V) polarization modes over $L$ pulses within one dwell. Detection is performed in one range-Doppler resolution cell, and each pulse return occupies one normalized temporal mode after matching to the known pulse shape, delay, and Doppler shift. The complex amplitudes form the polarization-time code matrix
\begin{equation}
\bm X=\begin{bmatrix} x_{H,1} & \cdots & x_{H,L}\\ x_{V,1} & \cdots & x_{V,L}\end{bmatrix},\qquad \|\bm X\|_F^2=E,
\label{eq:code}
\end{equation}
where $E$ is the mean number of transmitted photons in the dwell, and pulse $t$ carries the product coherent state $|x_{H,t}\rangle_H|x_{V,t}\rangle_V$. The numerical results use $L=2$ and the codes
\begin{equation}
\begin{aligned}
&\bm X_{\mathrm{A}}=\begin{bmatrix} c_1 & -c_2^\ast\\ c_2 & c_1^\ast\end{bmatrix},\quad |c_1|^2+|c_2|^2=\frac{E}{2},\\
&\bm X_{\mathrm{T}}=\sqrt{\frac{E}{2}}\,\bm I_2,\qquad
\bm X_{\mathrm{H}}=\sqrt{\frac{E}{2}}\begin{bmatrix}1&1\\0&0\end{bmatrix},\\
&\bm X_{\mathrm{S}}=\frac{\sqrt E}{2}\begin{bmatrix}1&1\\1&1\end{bmatrix},\qquad
\bm X_{\mathrm{C}}=\frac{\sqrt E}{2}\begin{bmatrix}1&1\\ j&j\end{bmatrix},
\end{aligned}
\label{eq:codes}
\end{equation}
namely, the Alamouti code \cite{Alamouti1998,Howard2007}, time-division full polarimetry, single-polarization transmission, simultaneous transmission of H and V (STAR) \cite{Doviak2000}, and circular transmission as in compact polarimetry \cite{Raney2007}. The receiver observes both polarizations in every pulse, which gives $K=2L$ receive modes ordered as $(1H,1V,\ldots,LH,LV)$. The single-channel radar is the exception and observes the $K=L$ H modes only.

A monostatic target has the $2\times2$ scattering matrix $\bm S$ with elements $S_{HH}$, $S_{HV}$, $S_{VH}$, and $S_{VV}$, where $S_{HV}=S_{VH}$ by reciprocity in the backscatter alignment convention \cite{LeePottier2009}. With $\bm s=[S_{HH},S_{HV},S_{VV}]^T$, we have $\vecop(\bm S)=\bm B\bm s$, where $\bm B\in\{0,1\}^{4\times3}$ places $S_{HV}$ in both cross-polar positions. A Swerling~I polarimetric target \cite{Swerling1960,Novak1989} has
\begin{equation}
\bm s\sim\CN(\bm 0,\bm C),\qquad \bm C\succeq\bm 0,
\label{eq:swerling}
\end{equation}
which is constant over the dwell and independent between dwells. We normalize $\E|S_{HH}|^2=1$ and absorb the radar equation into a two-way power transmissivity $\kappa\ll1$. A common reflection-symmetric model is \cite{Novak1989,LeePottier2009}
\begin{equation}
\bm C=\begin{bmatrix}1&0&\rho\sqrt\gamma\\0&\varepsilon&0\\\rho^\ast\sqrt\gamma&0&\gamma\end{bmatrix},
\label{eq:C3}
\end{equation}
with cross-polar ratio $\varepsilon$, copolar ratio $\gamma$, and copolar correlation $\rho$. A rotation of the target by $\psi$ about the line of sight maps $\bm S$ to $\bm S_\psi=\bm R_\psi\bm S\bm R_\psi^T$, where $\bm R_\psi$ is the planar rotation matrix. Hence, $\vecop(\bm S_\psi)=\bm T_\psi\vecop(\bm S)$ with $\bm T_\psi=\bm R_\psi\otimes\bm R_\psi$.

In pulse $t$, the field incident on the target is $\bm x_t$, the $t$th column of $\bm X$, and the reflected field in the receive polarization modes is $\sqrt\kappa\,\bm S\bm x_t=\sqrt\kappa\,(\bm x_t^T\otimes\bm I_2)\vecop(\bm S)$. Stacking the pulses gives the received coherent amplitude
\begin{equation}
\bm\alpha(\bm s)=\sqrt\kappa\,\bm A\bm B\bm s,\qquad \bm A=\bm X^T\otimes\bm I_2.
\label{eq:alpha}
\end{equation}
The background is thermal with $N_B$ photons per mode. Following the standard convention \cite{Tan2008,Guha2009}, its brightness is the same under both hypotheses, so the target has no passive signature. Let $\tau(\bm R)$ denote the zero-mean Gaussian state of the receive modes $\bm b$ with correlation matrix $R_{ij}=\langle b_j^\dagger b_i\rangle$, which is a product of thermal states when $\bm R$ is diagonal, and let $D(\bm\alpha)$ be the multimode displacement operator. The hypotheses are
\begin{equation}
\begin{aligned}
&\mathcal H_0\qquad \rho_0=\tau(N_B\bm I_K),\\
&\mathcal H_1\qquad \rho_1(\bm s)=D(\bm\alpha(\bm s))\,\tau(N_B\bm I_K)\,D^\dagger(\bm\alpha(\bm s)).
\end{aligned}
\label{eq:hyp}
\end{equation}
We define the reference received photon number $\NR=\kappa E$, the mean received photon number of a unit HH target illuminated with the whole dwell energy in one polarization. It references the transmitted energy and differs from the photon number collected by each scheme, which equals $\tr\bm\Sigma$ with $\bm\Sigma$ defined in \eqref{eq:Sigma}.

\subsection{Receiver Knowledge}
The code $\bm X$, $\kappa$, $N_B$, and the pulse mode shapes are known, and the realization $\bm s$ is unknown. Two problems are distinguished. In the \emph{conditional problem}, the covariance $\bm C$, the orientation $\psi$, and the interpulse phases are also known. Its minimum error probability $P_e^\star$ is called the conditional Helstrom limit. In the \emph{unknown-parameter problem}, the orientation or the interpulse phases are random with a given distribution, or are fixed but unknown, and the receiver cannot adapt its measurement to them. The minimum average error probability is then denoted by $\bar P_e$. Invariance of $P_e^\star$ to a parameter does not imply that one measurement attains $P_e^\star$ for all its values, because the optimal measurement basis can still depend on the parameter. Proposition~\ref{prop:count} relates $P_e^\star$ and $\bar P_e$.

\subsection{Gaussian Reduction of the Fluctuating Return}
\begin{lemma}\label{lem:gauss}
Under \eqref{eq:swerling}, the target-averaged state under $\mathcal H_1$ is $\rho_1=\E_{\bm s}[\rho_1(\bm s)]=\tau(N_B\bm I_K+\bm\Sigma)$ with signal correlation matrix
\begin{equation}
\bm\Sigma=\kappa\,\bm A\bm B\bm C\bm B^H\bm A^H.
\label{eq:Sigma}
\end{equation}
\end{lemma}
\begin{IEEEproof}
The Glauber--Sudarshan representation of $\tau(N_B\bm I_K)$ over coherent amplitudes is the $\CN(\bm 0,N_B\bm I_K)$ density \cite{Weedbrook2012}, and the displacement shifts its mean to $\bm\alpha(\bm s)$. By \eqref{eq:swerling} and \eqref{eq:alpha}, $\bm\alpha(\bm s)\sim\CN(\bm 0,\bm\Sigma)$, because a linear map preserves the circular Gaussian law. Averaging over this mean gives the $\CN(\bm 0,N_B\bm I_K+\bm\Sigma)$ density, which represents $\tau(N_B\bm I_K+\bm\Sigma)$. For $N_B=0$, a point mass replaces the background density.
\end{IEEEproof}

All polarimetric information is therefore carried by the $K\times K$ matrix $\bm\Sigma\succeq\bm 0$, whose eigendecomposition $\bm\Sigma=\bm U\,\mathrm{diag}(\sigma_1,\ldots,\sigma_r,0,\ldots,0)\,\bm U^H$ has $r=\mathrm{rank}(\bm\Sigma)\ge1$ and $\sigma_1\ge\cdots\ge\sigma_r>0$.

\subsection{Conditional Quantum-Limited Receiver}
\begin{theorem}\label{thm:opt}
In the conditional problem, let $V_{\bm U}$ be the passive linear interferometer that maps the receive modes $\bm b$ to the eigenmodes $\bm c=\bm U^H\bm b$. Then
\begin{equation}
V_{\bm U}\rho_0V_{\bm U}^\dagger=\bigotimes_{k=1}^{K}\tau(N_B),\qquad
V_{\bm U}\rho_1V_{\bm U}^\dagger=\bigotimes_{k=1}^{K}\tau(N_B+\sigma_k),
\label{eq:diag}
\end{equation}
with $\sigma_k=0$ for $k>r$, where $\tau(m)=\sum_{n\ge0}g_m(n)|n\rangle\langle n|$ and $g_m(n)=m^n/(m+1)^{n+1}$ is the Bose--Einstein law with mean $m$. The two states commute, and the following hold.
\begin{enumerate}
\item For $N_B>0$ and priors $\pi_0,\pi_1>0$, the minimum error probability is attained by photon counting on $c_1,\ldots,c_r$ followed by the test
\begin{equation}
\begin{gathered}
\Lambda(\bm n)=\sum_{k=1}^{r}w_kn_k\ \underset{\mathcal H_0}{\overset{\mathcal H_1}{\gtrless}}\ \eta,\\
w_k=\ln\frac{(N_B+\sigma_k)(N_B+1)}{N_B(N_B+\sigma_k+1)},\\
\eta=\sum_{k=1}^{r}\ln\frac{N_B+\sigma_k+1}{N_B+1}+\ln\frac{\pi_0}{\pi_1}.
\end{gathered}
\label{eq:test}
\end{equation}
For equal priors, the conditional Helstrom limit is
\begin{equation}
\begin{gathered}
P_e^\star=\tfrac12\big[1-F_0(\eta)+F_1(\eta)\big],\\
F_h(\eta)=\Pr\nolimits_h\{\Lambda(\bm n)\le\eta\}.
\end{gathered}
\label{eq:Pe}
\end{equation}
\item For $N_B=0$, any detected photon implies $\mathcal H_1$. The vacuum outcome is assigned to $\mathcal H_0$ if $\pi_0\ge\pi_1/\det(\bm I_K+\bm\Sigma)$ and to $\mathcal H_1$ otherwise, so that
\begin{equation}
P_e^\star=\min\Big\{\pi_0,\ \frac{\pi_1}{\det(\bm I_K+\bm\Sigma)}\Big\}.
\label{eq:Pe0}
\end{equation}
The first assignment always applies for equal priors, which gives $P_e^\star=1/[2\det(\bm I_K+\bm\Sigma)]$.
\item The most powerful test of size $\alpha\in(0,1)$ declares $\mathcal H_1$ with probability one if $\Lambda(\bm n)>\eta_\alpha$, with probability $\nu_\alpha$ if $\Lambda(\bm n)=\eta_\alpha$, and with probability zero otherwise. Here, $\eta_\alpha$ is the smallest support point of $\Lambda$ with $\Pr_0\{\Lambda>\eta_\alpha\}\le\alpha$, and
\begin{equation}
\nu_\alpha=\frac{\alpha-\Pr_0\{\Lambda(\bm n)>\eta_\alpha\}}{\Pr_0\{\Lambda(\bm n)=\eta_\alpha\}}.
\label{eq:rand}
\end{equation}
For $N_B=0$, the boundary is the vacuum outcome and $\nu_\alpha=\alpha$. Randomization is needed because $\Lambda$ is discrete, and the deterministic test at $\eta_\alpha$ generally has a size smaller than $\alpha$.
\end{enumerate}
\end{theorem}
\begin{IEEEproof}
Any unitary $\bm U$ is realized by a network of beam splitters and phase shifters, and the resulting Gaussian unitary maps $\tau(\bm R)$ to $\tau(\bm U^H\bm R\bm U)$ \cite{Weedbrook2012}. Lemma~\ref{lem:gauss} then gives \eqref{eq:diag}. Both states are diagonal in the Fock basis of $\bm c$ and therefore commute. The Helstrom measurement projects onto the positive part of $\pi_1\rho_1-\pi_0\rho_0$ \cite{Helstrom1976}, which is diagonal in the same basis, so photon counting followed by the likelihood-ratio test is optimal. For $N_B>0$, the likelihood ratio of the counts is $e^{\Lambda(\bm n)}\prod_{k\le r}(N_B+1)/(N_B+\sigma_k+1)$, and comparing it with $\pi_0/\pi_1$ gives \eqref{eq:test}. The weights are positive because $(N_B+\sigma)(N_B+1)>N_B(N_B+\sigma+1)$ for $\sigma>0$, and modes with $\sigma_k=0$ carry no information. For $N_B=0$, the vacuum outcome has weighted probabilities $\pi_0$ and $\pi_1\prod_kg_{\sigma_k}(0)=\pi_1/\det(\bm I_K+\bm\Sigma)$, and assigning it to the larger one gives \eqref{eq:Pe0}. The third statement is the Neyman--Pearson lemma applied to $\bm n$, to which the quantum problem reduces for commuting states \cite{Helstrom1976}.
\end{IEEEproof}

\begin{remark}
The optimality of photon counting for commuting thermal states is a standard result \cite{Helstrom1969,Helstrom1970,Helstrom1976} and is not claimed here. Theorem~\ref{thm:opt} establishes the exact reduction of polarimetric detection to this case and identifies the modes, the weights, and the error probabilities.
\end{remark}

The distribution functions in \eqref{eq:Pe} are exact finite sums. Order the eigenmodes so that $w_r$ is the smallest weight, and let $q_{h,k}=m_{h,k}/(m_{h,k}+1)$ with $m_{0,k}=N_B$ and $m_{1,k}=N_B+\sigma_k$. For $\eta\ge0$, summing the last count in closed form gives
\begin{multline}
F_h(\eta)=\sum_{\bm n'\in\mathcal L(\eta)}\ \prod_{k=1}^{r-1}g_{m_{h,k}}(n_k)\\
\times\Big[1-q_{h,r}^{\lfloor(\eta-\sum_{k<r}w_kn_k)/w_r\rfloor+1}\Big],
\label{eq:finite}
\end{multline}
where $\mathcal L(\eta)=\{\bm n'\in\mathbb N^{r-1}\mid\sum_{k<r}w_kn_k\le\eta\}$ is a finite set, and $F_h(\eta)=0$ for $\eta<0$. Expression \eqref{eq:finite} has no truncation error.

\subsection{Total-Count Receiver and Unknown Parameters}
The conditional Helstrom receiver requires the eigenvectors $\bm U$, which depend on the target orientation and on the interpulse phases. The total-count receiver avoids this requirement. It counts photons in each of the $K$ receive modes without an interferometer, adds the counts to obtain $T$, and compares $T$ with an integer threshold.

\begin{proposition}\label{prop:count}
The following statements hold for the total-count receiver.
\begin{enumerate}
\item The probability generating function of $T$ is $\E_h[z^T]=\prod_{k=1}^{K}[1+m_{h,k}(1-z)]^{-1}$, and under $\mathcal H_0$,
\begin{equation}
\Pr\nolimits_0\{T\ge t\}=I_{q_0}(t,K),\qquad q_0=\frac{N_B}{N_B+1},
\label{eq:negbin}
\end{equation}
where $I_x(a,b)$ is the regularized incomplete beta function. For known $N_B$, the receiver therefore has a constant false-alarm rate with respect to the target parameters.
\item The law of $T$ depends on $\bm\Sigma$ through its eigenvalues only. If these do not depend on a parameter, neither does the performance of this receiver, whether the parameter is known or not.
\item For equal priors, let $P_e^{T}$ be the Bayes error of this receiver with its best threshold. For $N_B=0$, $P_e^{T}=P_e^\star$. For fixed $N_B>0$, code, and target covariance, $P_e^{T}/P_e^\star\to1$ as $\NR\to\infty$.
\item Let $\theta$ be a parameter with any distribution such that the nonzero spectrum of $\bm\Sigma_\theta$ is the same for all $\theta$. Then
\begin{equation}
P_e^\star\le\bar P_e\le P_e^{T},
\label{eq:sandwich}
\end{equation}
and the minimax error over a fixed but unknown $\theta$ lies in the same interval. Hence, for equal priors, $\bar P_e=P_e^\star$ if $N_B=0$, and $\bar P_e/P_e^\star\to1$ as $\NR\to\infty$ if $N_B>0$.
\end{enumerate}
\end{proposition}
\begin{IEEEproof}
Passive networks conserve the total photon number, so $T$ is the sum of the counts of the eigenmodes in \eqref{eq:diag}, which are independent Bose--Einstein variables. This gives the generating function and statement~2. Under $\mathcal H_0$, the sum of $K$ independent geometric variables is negative binomial with the tail \eqref{eq:negbin}.

For statement~3 with $N_B=0$, both tests declare $\mathcal H_1$ if and only if a photon is detected. Let $N_B>0$, $w_\infty=\ln(1+1/N_B)$, and $\eta_0=\sum_{k\le r}\ln(1+\sigma_k/(N_B+1))$, and take the integer threshold $t=\lceil(\eta_0+K\ln\eta_0)/w_\infty\rceil$. The union bound for the negative binomial tail gives
\begin{equation}
\Pr\nolimits_0\{T\ge t\}\le\binom{t+K-1}{K-1}q_0^t=O\Big(\frac{1}{\eta_0\prod_k\sigma_k}\Big),
\end{equation}
because $q_0^t\le e^{-\eta_0}\eta_0^{-K}$ and $t=O(\eta_0)$. Let $T_s\le T$ be the count of the $r$ signal eigenmodes. Since $T<t$ implies $T_s<t$ and $g_m(n)\le1/(m+1)$,
\begin{equation}
\begin{aligned}
\Pr\nolimits_1\{T<t\}&\le\Pr\nolimits_1\{T_s<t\}\\
&\le\binom{t+r-1}{r}\prod_{k=1}^{r}\frac{1}{N_B+\sigma_k+1},
\end{aligned}
\end{equation}
where the binomial coefficient counts the points of $\mathbb N^r$ with sum below $t$. The right side is $(\eta_0/w_\infty)^r(r!\prod_k\sigma_k)^{-1}[1+o(1)]$, which is the leading term of $2P_e^\star$ in \eqref{eq:asym}, and the false-alarm term is of lower order. Thus, $\limsup P_e^{T}/P_e^\star\le1$, and $P_e^{T}\ge P_e^\star$ by optimality.

For statement~4, the average error of any receiver that does not know $\theta$ is the average over $\theta$ of its conditional errors, each of which is at least $P_e^\star$. The upper bound follows from statement~2. The largest error over $\theta$ is at least the average error, which gives the minimax claim. The limits follow from statement~3.
\end{IEEEproof}

Statement~4 does not assert that $\bar P_e=P_e^\star$ at finite SNR when $N_B>0$. The same bounds hold for the miss probability at a fixed false-alarm probability.

\subsection{Diversity Order and High-SNR Behavior}
The high-SNR limit is taken with a fixed code shape, target covariance, rank $r$, and background $N_B$, while $\NR\to\infty$. Then $\sigma_k=\NR\lambda_k$ with fixed $\lambda_1,\ldots,\lambda_r>0$. Define $\Delta=\prod_{k=1}^{r}\sigma_k=\NR^r\prod_k\lambda_k$, and let $P_M$ and $P_{FA}$ denote the miss and false-alarm probabilities.

\begin{theorem}\label{thm:div}
For equal priors, the following hold.
\begin{enumerate}
\item If $N_B=0$, then $P_e^\star\sim1/(2\Delta)$.
\item If $N_B>0$ is fixed, then
\begin{equation}
P_e^\star\sim\frac{(\ln\Delta)^r}{2\,r!\,[\ln(1+1/N_B)]^r\,\Delta}.
\label{eq:asym}
\end{equation}
\item For every fixed $N_B\ge0$, the diversity order $-\lim_{\NR\to\infty}\ln P_e^\star/\ln\NR$ equals $r=\mathrm{rank}(\bm\Sigma)$. A positive background contributes the factor $(\ln\Delta)^r$.
\item For a fixed false-alarm probability $\alpha\in(0,1)$, let $t_\alpha$ be the smallest integer such that the count $T_s$ of the $r$ signal eigenmodes satisfies $\Pr_0\{T_s\ge t_\alpha\}\le\alpha$. The most powerful test satisfies, at every SNR,
\begin{equation}
\begin{aligned}
P_M&\ge(1-\alpha)\prod_{k=1}^{r}\frac{N_B+1}{N_B+\sigma_k+1},\\
P_M&\le\binom{t_\alpha+r-1}{r}\prod_{k=1}^{r}\frac{1}{N_B+\sigma_k+1}.
\end{aligned}
\label{eq:npbound}
\end{equation}
Hence, $P_M=\Theta(1/\Delta)$ without a logarithmic factor.
\end{enumerate}
\end{theorem}
\begin{IEEEproof}
Statement~1 follows from \eqref{eq:Pe0}. Let $N_B>0$ be fixed. The weights increase with $\sigma_k$ toward $w_\infty$ and satisfy $w_k=w_\infty+O(1/\NR)$. The threshold in \eqref{eq:test} equals $\eta=\ln\Delta-r\ln(N_B+1)+o(1)$. In the region $\Lambda(\bm n)\le\eta$, every $n_k$ is $O(\ln\Delta)$, so $g_{N_B+\sigma_k}(n_k)=(N_B+\sigma_k+1)^{-1}[1+O(\ln\Delta/\NR)]$ uniformly on that region. Therefore,
\begin{equation}
P_M=\frac{|\{\bm n\in\mathbb N^r\mid\Lambda(\bm n)\le\eta\}|}{\prod_k(N_B+\sigma_k+1)}\,[1+o(1)].
\end{equation}
Since the weights are bounded away from zero and infinity, the number of lattice points in the dilated simplex is $\eta^r/(r!\prod_kw_k)\,[1+O(1/\eta)]$. With $w_k\to w_\infty$, $\eta\sim\ln\Delta$, and $\prod_k(N_B+\sigma_k+1)\sim\Delta$, the miss probability equals twice the right side of \eqref{eq:asym} to leading order. For the false-alarm probability, $\Lambda(\bm n)\le w_\infty\sum_kn_k$ gives $P_{FA}\le\Pr_0\{\sum_kn_k>\eta/w_\infty\}=O(\eta^{r-1}e^{-\eta})=O((\ln\Delta)^{r-1}/\Delta)$, because $q_0^{\eta/w_\infty}=e^{-\eta}$ and the negative binomial tail adds a factor $O(\eta^{r-1})$. Thus, $P_{FA}=o(P_M)$, and \eqref{eq:asym} follows. Statement~3 is immediate.

For statement~4, the likelihood ratio is smallest at $\bm n=\bm 0$ because all weights are positive. Its value there is $\prod_k(N_B+1)/(N_B+\sigma_k+1)$. The miss probability is the expectation under $\mathcal H_0$ of the likelihood ratio times the probability of accepting $\mathcal H_0$, and the latter has mean $1-\alpha$, which proves the lower bound. The test $T_s\ge t_\alpha$ has size at most $\alpha$ and a miss probability no larger than the upper bound, by the counting argument of Proposition~\ref{prop:count}. The most powerful test is at least as good. For $N_B=0$, the same argument applies with $t_\alpha=1$ and the vacuum as the only outcome under $\mathcal H_0$.
\end{IEEEproof}

The leading term in \eqref{eq:asym} converges slowly when $N_B$ is small, because the acceptance region then contains few lattice points. A heuristic refinement replaces the volume of the simplex by its first-order corrected lattice count and retains the false-alarm term. This gives
\begin{equation}
P_e^\star\approx\frac{(\eta_0/w_\infty+r/2)^r}{2\,r!\prod_{k}(N_B+\sigma_k+1)}+\frac12 I_{q_0}\Big(\frac{\eta_0}{w_\infty}+1,r\Big),
\label{eq:refined}
\end{equation}
which has the same leading term as \eqref{eq:asym}. Its accuracy is assessed numerically in Section~III.

\begin{corollary}\label{cor:recip}
For a monostatic reciprocal target, $r\le\mathrm{rank}(\bm C)\le3$. If $\bm X\bm X^H$ has rank one, as for $\bm X_{\mathrm H}$, $\bm X_{\mathrm S}$, and $\bm X_{\mathrm C}$, then $r\le2$. If $\bm X\bm X^H=(E/2)\bm I_2$, the nonzero eigenvalues of $\bm\Sigma$ are $\NR/2$ times those of $\bm D^{1/2}\bm C\bm D^{1/2}$ with $\bm D=\bm B^H\bm B=\mathrm{diag}(1,2,1)$, and $\Delta=(\NR^3/4)\det\bm C$ for $\bm C\succ\bm 0$. For the model \eqref{eq:C3}, these eigenvalues are $\NR\varepsilon$ and $\frac{\NR}{4}\big[1+\gamma\pm\sqrt{(1-\gamma)^2+4|\rho|^2\gamma}\big]$.
\end{corollary}
\begin{IEEEproof}
The nonzero eigenvalues of $\bm\Sigma$ in \eqref{eq:Sigma} coincide with those of the $3\times3$ matrix $\kappa\bm C^{1/2}\bm B^H\bm A^H\bm A\bm B\bm C^{1/2}$, where
\begin{equation}
\bm A^H\bm A=\bm X^\ast\bm X^T\otimes\bm I_2=(\bm X\bm X^H)^\ast\otimes\bm I_2.
\label{eq:AHA}
\end{equation}
The rank is therefore at most $\mathrm{rank}(\bm C)$. It is at most two when $\bm X\bm X^H$ has rank one, because $\bm\alpha$ is then determined by $\bm S\bm x$ for a single vector $\bm x$. When $\bm X\bm X^H=(E/2)\bm I_2$, the matrix becomes $(\NR/2)\bm C^{1/2}\bm D\bm C^{1/2}$, whose determinant is $(\NR/2)^3\cdot2\det\bm C$. The eigenvalues for \eqref{eq:C3} follow because $S_{HV}$ is uncorrelated with the copolar elements.
\end{IEEEproof}

Reciprocity makes the two cross-polar elements identical, so a monostatic radar has at most three polarimetric looks rather than four.

\subsection{Photon Counting Versus Heterodyne Reception}
Ideal heterodyne detection measures both quadratures of each mode. For a Gaussian state $\tau(\bm R)$, the outcomes are distributed as $\CN(\bm 0,\bm R+\bm I_K)$, where the identity is the vacuum noise added by the joint measurement \cite{Weedbrook2012}. In the conditional problem with equal priors, the best decision rule based on these outcomes is the classical estimator-correlator, which in the eigenbasis of $\bm\Sigma$ compares $\sum_k\frac{\sigma_k}{(N_B+1)(N_B+1+\sigma_k)}|z_k|^2$ with $\eta_0$. Its error probability $P_e^{\mathrm{het}}$ follows exactly from the law of a weighted sum of independent exponential variables.

\begin{theorem}\label{thm:gain}
Let $r=\mathrm{rank}(\bm\Sigma)$ and let the priors be equal. For fixed $N_B>0$,
\begin{equation}
\begin{gathered}
P_e^{\mathrm{het}}\sim\frac{[(N_B+1)\ln\Delta]^r}{2\,r!\,\Delta},\\
\lim_{\NR\to\infty}\frac{P_e^{\mathrm{het}}}{P_e^\star}=\big[(1+N_B)\ln(1+1/N_B)\big]^r,
\end{gathered}
\label{eq:het}
\end{equation}
and for $N_B=0$ the ratio diverges as $(\ln\Delta)^r/r!$. Consequently, for fixed $N_B>0$, the ratio in decibels of the values of $\NR$ that the two receivers require for the same error probability tends, as this probability tends to zero, to
\begin{equation}
G_Q(N_B)=10\log_{10}\big[(1+N_B)\ln(1+1/N_B)\big]\ \mathrm{dB},
\label{eq:GQ}
\end{equation}
which does not depend on the code, the target covariance, or the diversity order. $G_Q$ is positive and decreasing in $N_B$, $G_Q\to\infty$ as $N_B\to0$, and $G_Q=4.343/(2N_B)+O(N_B^{-2})$~dB as $N_B\to\infty$.
\end{theorem}
\begin{IEEEproof}
The proof follows that of Theorem~\ref{thm:div} with continuous variables. The weights of the estimator-correlator tend to $1/(N_B+1)$, and its threshold satisfies $\eta_0\sim\ln\Delta$. To leading order, the miss probability is the probability that $r$ independent exponential variables with means $N_B+1+\sigma_k$ fall in the simplex $\sum_k|z_k|^2\le(N_B+1)\eta_0$, which equals $[(N_B+1)\eta_0]^r/(r!\Delta)$. The false-alarm probability is of order $(\ln\Delta)^{r-1}/\Delta$. Dividing by \eqref{eq:asym} gives \eqref{eq:het}. Because both errors decay as $(\ln\NR)^r/\NR^r$, a limiting error ratio $c^r$ corresponds to a limiting ratio $c$ of the required values of $\NR$. The function $f(N)=(1+N)\ln(1+1/N)$ satisfies $f(N)>1$ because $\ln(1+x)>x/(1+x)$ for $x>0$, and $f'(N)=\ln(1+1/N)-1/N<0$. The expansion $f(N)=1+1/(2N)+O(N^{-2})$ gives the large-$N_B$ behavior.
\end{IEEEproof}

The gain originates in the unit of vacuum noise in the heterodyne law, which doubles the effective noise when $N_B=1$ and dominates it when $N_B\ll1$. Three qualifications apply. First, $G_Q$ is a limit for $\NR\to\infty$ at fixed $N_B$, and the gain at a fixed error probability remains finite as $N_B\to0$ (Section~\ref{sec:gain}). Second, for the Neyman--Pearson test, let $\NR\to\infty$ first at fixed $\alpha$. The product $P_M\Delta$ then tends to constants that, as $\alpha\to0$, behave as $[\ln(1/\alpha)/w_\infty]^r/r!$ for photon counting and $[(N_B+1)\ln(1/\alpha)]^r/r!$ for heterodyne reception. The gain therefore tends to $G_Q$ when the limits are taken in this order. Third, $G_Q$ compares two measurements for one illumination class. It is not an entanglement-assisted advantage. For $r=1$ and $N_B\gg1$, using $\eta_0$ in place of the asymptotically equivalent $\ln\Delta$ in \eqref{eq:het} gives the law $\ln(\mathrm{SNR})/(2\,\mathrm{SNR})$ with $\mathrm{SNR}=\sigma_1/N_B$, in agreement with the heterodyne benchmark of \cite{Zhuang2017PRA} for bright background.

\subsection{Polarization-Time Code Analysis}
Let $\bm P=\bm X\bm X^H$ denote the polarization Gram matrix of the code, so that $\tr\bm P=E$. A code is called orthogonal when $\bm P=(E/2)\bm I_2$. The Alamouti and time-division codes in \eqref{eq:codes} are orthogonal designs \cite{Tarokh1999}, and the other three have rank one.

\begin{proposition}\label{prop:gram}
For any number of pulses $L$, the nonzero eigenvalues of $\bm\Sigma$ depend on $\bm X$ only through $\bm P$. Consequently, the following hold.
\begin{enumerate}
\item Replacing $\bm X$ by $\bm X\bm\Phi$ with $\bm\Phi=\mathrm{diag}(e^{j\phi_1},\ldots,e^{j\phi_L})$ leaves the spectrum unchanged. Interpulse phases therefore change neither $P_e^\star$, which assumes that they are known, nor the performance of the total-count receiver, which does not use them. They do change the measurement basis of Theorem~\ref{thm:opt}, and for unknown phases the optimum error is bounded by \eqref{eq:sandwich}.
\item A full-rank $\bm P$ requires at least two pulses. Every code with $L>2$ has the same $P_e^\star$ as a two-pulse code with the same $\bm P$. The total-count receiver, which also collects the background of all $2L$ modes, performs best with the smallest $L$ that realizes $\bm P$.
\end{enumerate}
\end{proposition}
\begin{IEEEproof}
The first claim follows from \eqref{eq:AHA}, which holds for any $L$. Statement~1 follows from $\bm X\bm\Phi\bm\Phi^H\bm X^H=\bm P$ and from Proposition~\ref{prop:count}. For statement~2, $\mathrm{rank}\,\bm P\le\min(2,L)$, and every $2\times2$ matrix $\bm P\succeq\bm 0$ with trace $E$ is the Gram matrix of some two-pulse code. An additional noise-only mode adds an independent count with the same law under both hypotheses, which cannot improve a test.
\end{IEEEproof}

\begin{lemma}\label{lem:equiv}
Rotating the target by $\psi$ leaves the nonzero spectrum of $\bm\Sigma$ equal to that obtained by replacing $\bm P$ by $\bm R_\psi^T\bm P\bm R_\psi$ with the target fixed. Moreover, for every code with $\bm P\succ\bm 0$ and every reciprocal target with $\bm C\succ\bm 0$,
\begin{equation}
\prod_{k=1}^{3}\sigma_k=\kappa^3E\,\det(\bm C)\det(\bm P),
\label{eq:detid}
\end{equation}
which does not depend on the target orientation.
\end{lemma}
\begin{IEEEproof}
The nonzero eigenvalues of $\bm\Sigma$ are those of $\kappa(\bm P^\ast\otimes\bm I_2)\bm T_\psi\bm B\bm C\bm B^H\bm T_\psi^T$. A cyclic permutation and $\bm T_\psi^T(\bm P^\ast\otimes\bm I_2)\bm T_\psi=(\bm R_\psi^T\bm P\bm R_\psi)^\ast\otimes\bm I_2$ give the first claim. For the second, the product of the nonzero eigenvalues equals $\kappa^3\det(\bm C)\det(\bm M)$ with $\bm M=\bm B^H(\bm P^\ast\otimes\bm I_2)\bm B$. Using $P_{12}^\ast=P_{21}$, a direct expansion gives
\begin{equation}
\bm M=\begin{bmatrix}P_{11}&P_{21}&0\\P_{12}&E&P_{21}\\0&P_{12}&P_{22}\end{bmatrix},
\end{equation}
whose determinant is $P_{11}(EP_{22}-|P_{12}|^2)-|P_{12}|^2P_{22}=E\det\bm P$ since $P_{11}+P_{22}=E$. Finally, the map $\bm S\mapsto\bm R_\psi\bm S\bm R_\psi^T$ acts on $\bm s$ through a matrix of unit determinant, so $\det\bm C$ does not change with $\psi$.
\end{IEEEproof}

\begin{theorem}\label{thm:code}
The following statements hold for monostatic reciprocal targets, with codes compared at equal $E$.
\begin{enumerate}
\item For an orthogonal code, the nonzero spectrum of $\bm\Sigma$ is invariant to the target orientation and to any unitary change of the polarization basis. Consequently, so are $P_e^\star$, the conditional Neyman--Pearson performance, and the law of the total count, and \eqref{eq:sandwich} applies to an unknown orientation.
\item The diversity order equals $\mathrm{rank}(\bm C)$ if $\bm P\succ\bm 0$, whether or not the code is orthogonal, and is at most two if $\mathrm{rank}\,\bm P=1$.
\item Let $\bm C\succ\bm 0$, $\bm P\succ\bm 0$, and let the priors be equal. For fixed $N_B$ and every target orientation, as $\NR\to\infty$,
\begin{equation}
\frac{P_e^\star(\bm X)}{P_e^\star(\bm X_{\mathrm{orth}})}\to\frac{E^2}{4\det\bm P}\ge1,
\label{eq:loss}
\end{equation}
with equality if and only if the code is orthogonal. The corresponding asymptotic SNR loss is $\frac{10}{3}\log_{10}\frac{E^2}{4\det\bm P}$~dB.
\item Let $N_B=0$, let the priors be equal, let the target orientation be uniform, and let $\bm C$ be reflection symmetric. Then orthogonal codes minimize both $\E_\psi[P_e^\star]$ and the largest error over $\psi$ at every $\NR$. The vacuum test attains $P_e^\star$ without knowledge of $\psi$, so the statement also holds for an unknown orientation.
\item A two-pulse orthogonal code has $\max_{p,t}|x_{p,t}|^2\ge E/4$, with equality if and only if all entries have modulus $\sqrt E/2$. Every such balanced code equals a balanced Alamouti code, $|c_1|=|c_2|$, up to a phase on the second pulse, which by Proposition~\ref{prop:gram} does not change its conditional performance.
\end{enumerate}
\end{theorem}
\begin{IEEEproof}
Statement~1 follows from Lemma~\ref{lem:equiv} because $\bm R_\psi^T(E/2)\bm I_2\bm R_\psi=(E/2)\bm I_2$, and similarly for any unitary basis change. For statement~2, if $\bm P\succ\bm 0$, then $\bm A$ and $\bm A\bm B$ have full column rank and $\mathrm{rank}(\bm\Sigma)=\mathrm{rank}(\bm C)$. The rank-one case is Corollary~\ref{cor:recip}. For statement~3, Theorem~\ref{thm:div} shows that $P_e^\star$ depends on the code at leading order only through $\Delta$, with a logarithmic factor whose ratio between two codes tends to one. By \eqref{eq:detid}, the ratio of the $\Delta$ values is $(E^2/4)/\det\bm P$ for every orientation, and $\det\bm P\le(\tr\bm P/2)^2$ with equality if and only if $\bm P\propto\bm I_2$. For statement~4, \eqref{eq:Pe0} gives $P_e^\star=\frac12\exp[-\ln\det(\bm I+\bm\Sigma)]$. The map $\bm P\mapsto\ln\det(\bm I+\bm\Sigma)$ is concave because the determinant equals that of the identity plus a matrix linear in $\bm P^\ast$. Hence, $P_e^\star$ is log-convex, and therefore convex, in $\bm P$, and so is its orientation average $J(\bm P)$. By Lemma~\ref{lem:equiv} and reflection symmetry, $J$ is invariant under $\bm P\mapsto\bm G\bm P\bm G^T$ for every $\bm G$ in the orthogonal group $O(2)$. Averaging over the group and using convexity gives $J(\bar{\bm P})\le J(\bm P)$ with $\bar{\bm P}=\E_{\bm G}[\bm G\bm P\bm G^T]$, and since $O(2)$ acts irreducibly on $\mathbb C^2$, $\bar{\bm P}=(E/2)\bm I_2$. The largest error over $\psi$ is at least the average, with equality for an orthogonal code by statement~1. The vacuum test does not depend on $\psi$. For statement~5, the four entries have total energy $E$, so the largest is at least $E/4$. If all moduli equal $\sqrt E/2$, orthogonality of the rows makes the second column a multiple of $[-x_{V,1}^\ast,x_{H,1}^\ast]^T$ with a unit-modulus factor, which is the Alamouti pattern with $c_1=x_{H,1}$ and $c_2=x_{V,1}$ up to a phase on the second pulse.
\end{IEEEproof}

Theorem~\ref{thm:code} separates three properties. Diversity requires only a full-rank Gram matrix, that is, two linearly independent polarization states over the dwell. Coding gain is maximized asymptotically by orthogonality, which also provides orientation invariance. Orthogonal codes have the same ideal detection limits and differ only in peak photon number. For two pulses of equal total energy, the balanced Alamouti code halves the peak of time division from $E/2$ to $E/4$, because each polarization radiates in both pulses. For $N_B>0$, finite-SNR optimality of orthogonal codes is not proved. The determinant in \eqref{eq:loss} plays the role of the classical determinant criterion \cite{Tarokh1998}. The statistic \eqref{eq:test} is the photon-counting counterpart of the classical polarimetric detectors in \cite{Novak1989,Novak1993}, whose exponential statistics are recovered as $N_B\to\infty$.

\subsection{Receiver Implementation and Computation}
The conditional Helstrom receiver of Fig.~\ref{fig:system} stores the return of the first pulse for one PRI, applies the interferometer $\bm U^H$ across polarizations and pulses, and counts photons in the signal eigenmodes. The total-count receiver needs neither the storage nor interpulse coherence. If every mode undergoes the same pure loss with a vacuum environment before an otherwise ideal detector, a detection efficiency $\vartheta$ replaces $N_B$ and $\bm\Sigma$ by $\vartheta N_B$ and $\vartheta\bm\Sigma$, and all results apply to the scaled values. Dark counts, which need not follow the Bose--Einstein law, dead time, and limited photon-number resolution are not modeled.

Bayes results are computed from \eqref{eq:Pe} and \eqref{eq:finite}. Neyman--Pearson results for photon counting use exact count distributions and the boundary randomization \eqref{eq:rand}, whereas heterodyne statistics are continuous and need no randomization. As an independent check of Lemma~\ref{lem:gauss} and Theorem~\ref{thm:opt}, a Monte Carlo simulation that does not use the Gaussian reduction draws $\bm s$ from \eqref{eq:swerling}, forms $\bm\alpha(\bm s)$ by \eqref{eq:alpha}, adds a background amplitude $\bm\xi\sim\CN(\bm 0,N_B\bm I_K)$, and draws the eigenmode counts as Poisson variables with intensities given by the squared magnitudes of the entries of $\bm U^H(\bm\alpha+\bm\xi)$.

\section{Numerical Results and Discussion}

\subsection{Setup and Comparison Assumptions}
Unless stated otherwise, the target is \eqref{eq:C3} with $\varepsilon=0.2$, $\gamma=1$, and $\rho=0.3$ at orientation $\psi=0$. This illustrative covariance does not represent a measured target class, and its influence is examined in Section~\ref{sec:pd}. Every comparison assumes coherent-state illumination and fixes two pulses, the total transmitted energy $E$, the transmissivity $\kappa$, and the background $N_B$ per mode. The optimal photon-counting and optimal heterodyne receivers solve the conditional problem, whereas the total-count receiver and the heterodyne energy detector use only $N_B$ and $K$. The number of observed modes is $K=4$ except for the single-channel radar, for which $K=2$. As listed in Table~\ref{tab:schemes}, the collected signal photon number $\tr\bm\Sigma$ is $1.2\NR$ for the dual-polarized receivers and $\NR$ for the single-channel radar. Table~\ref{tab:regimes} lists the ideal thermal occupation $N_B=[\exp(hf/k_BT)-1]^{-1}$ and the corresponding $G_Q$. Atmospheric emission, loss, and receiver noise are excluded, so the table does not predict a system noise temperature.

\begin{figure}[t]
\centering
\includegraphics[width=0.87\columnwidth]{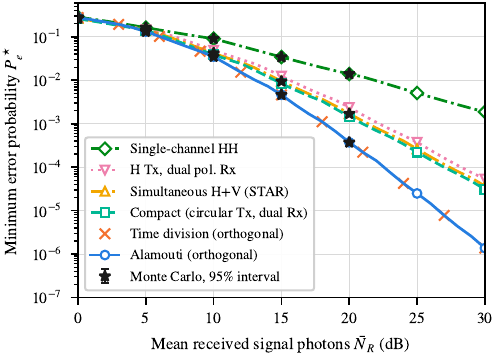}
\caption{Conditional Helstrom limit for $N_B=0.1$, $\psi=0$, and equal priors. Curves and crosses are exact values. Stars are Monte Carlo estimates with 95\% confidence intervals, which are mostly smaller than the markers.}
\label{fig:pe}
\end{figure}

\begin{table}[t]
\centering
\caption{Polarization Schemes and Their Signal Spectra at $\psi=0$}
\label{tab:schemes}
\renewcommand{\arraystretch}{1.12}
\setlength{\tabcolsep}{4pt}
\begin{tabular}{lccccc}
\hline
Scheme & $r$ & $\lambda_k$ & $\sum_k\lambda_k$ & $\prod_k\lambda_k$ & Peak\\
\hline
Single-channel HH & 1 & 1 & 1 & 1 & $E/2$\\
H Tx, dual Rx & 2 & 1, 0.2 & 1.2 & 0.2 & $E/2$\\
STAR & 2 & 0.85, 0.35 & 1.2 & 0.298 & $E/4$\\
Compact (circular) & 2 & 0.65, 0.55 & 1.2 & 0.358 & $E/4$\\
Time division & 3 & 0.65, 0.35, 0.2 & 1.2 & 0.0455 & $E/2$\\
Alamouti & 3 & 0.65, 0.35, 0.2 & 1.2 & 0.0455 & $E/4$\\
\hline
\end{tabular}
\\[2pt]
\parbox{\columnwidth}{\footnotesize $\lambda_k=\sigma_k/\NR$. Peak is the largest photon number per channel per pulse for $|c_1|=|c_2|$. The spectra of the orthogonal codes and of the compact scheme do not change with $\psi$. For H Tx with dual Rx and for STAR, $\prod_k\lambda_k$ varies between 0.2 and 0.298.}
\end{table}

\begin{table}[h]
\centering
\caption{Ideal Thermal Occupation and Asymptotic Measurement Gain}
\label{tab:regimes}
\renewcommand{\arraystretch}{1.12}
\begin{tabular}{cccc}
\hline
Frequency & Temperature & $N_B$ & $G_Q$ (dB)\\
\hline
10 GHz & 290 K & 604 & 0.004\\
94 GHz & 290 K & 63.8 & 0.034\\
300 GHz & 290 K & 19.6 & 0.107\\
94 GHz & 2.725 K & 0.236 & 3.11\\
300 GHz & 2.725 K & 0.0051 & 7.25\\
\hline
\end{tabular}
\end{table}

\begin{figure*}[t]
\centering
\includegraphics[width=0.84\textwidth]{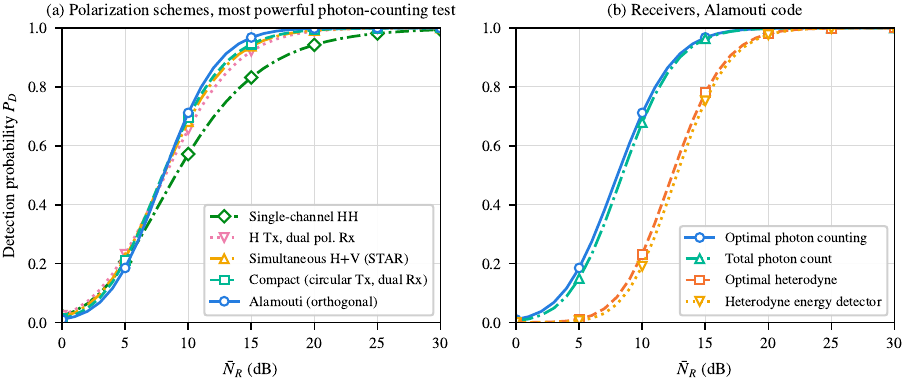}
\caption{Detection probability at $P_{FA}=10^{-6}$ and $N_B=0.1$. Photon-counting tests are randomized according to \eqref{eq:rand}. (a) Polarization schemes with the most powerful photon-counting test in the conditional problem. (b) Receivers for the Alamouti code.}
\label{fig:np}
\end{figure*}

\subsection{Error Probability and Diversity}
Fig.~\ref{fig:pe} shows the conditional Helstrom limit of the six schemes for $N_B=0.1$, computed from the exact expression \eqref{eq:finite}. The slopes are consistent with Theorem~\ref{thm:div}. At 30~dB, the single-channel radar has order one and reaches $1.9\times10^{-3}$, the three rank-one codes have order two and reach between $3.1\times10^{-5}$ and $5.3\times10^{-5}$, and the two orthogonal codes have order three and reach $1.4\times10^{-6}$. The orthogonal codes coincide because they have the same Gram matrix.

The Monte Carlo points use $10^6$ trials per hypothesis, and all 15 estimates lie within 1.7 standard errors of the exact values. The smallest estimate, for the Alamouti code at 20~dB, is based on 645 misses and 101 false alarms. It equals $(3.73\pm0.27)\times10^{-4}$ at 95\% confidence, against an exact value of $3.73\times10^{-4}$. All smaller probabilities in this article are analytical and are not validated empirically.

\subsection{Detection Probability}\label{sec:pd}
Fig.~\ref{fig:np}(a) shows the detection probability of the randomized most powerful test at $P_{FA}=10^{-6}$ and $N_B=0.1$. To reach $P_D=0.9$, the Alamouti radar needs 12.7~dB, compared with 13.4~dB for compact polarimetry, 13.7~dB for STAR, 14.3~dB for H transmission with dual reception, and 17.5~dB for the single-channel radar. At $P_D=0.99$, the requirements are 17.1, 19.1, 19.5, 20.3, and 27.7~dB, respectively. The savings of 10.6~dB relative to the single-channel radar and 2.0~dB relative to the best rank-one scheme are polarization-diversity effects. They are not evidence of a quantum advantage, because all schemes use photon counting. The first saving includes the 0.8~dB of additional mean signal energy collected by the dual-polarized receiver.

\begin{figure}[t]
\centering
\includegraphics[width=0.87\columnwidth]{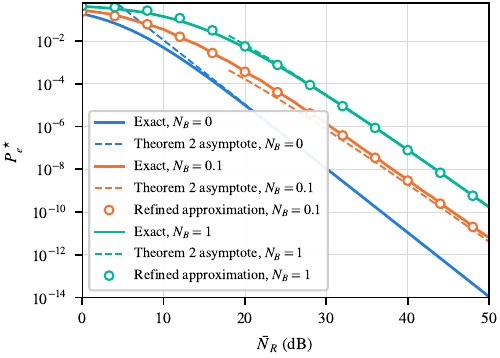}
\caption{Exact conditional Helstrom limit of the Alamouti radar, the asymptote of Theorem~\ref{thm:div}, and the refined approximation \eqref{eq:refined}.}
\label{fig:asym}
\end{figure}

Fig.~\ref{fig:np}(b) compares receivers for the Alamouti code at fixed illumination. The total-count receiver loses 0.28~dB at $P_D=0.9$ with respect to the optimal photon counter. By the Neyman--Pearson form of \eqref{eq:sandwich}, this value also bounds the loss due to an unknown orientation or interpulse phase. The optimal heterodyne receiver and the heterodyne energy detector need 16.9 and 17.2~dB, which is 4.2 and 4.5~dB more than the optimal photon counter. The first value is close to $G_Q(0.1)=4.21$~dB.

The effect of the target covariance was examined for 48 reflection-symmetric models with $\varepsilon\in\{0.05,0.1,0.2,0.4\}$, $\gamma\in\{0.5,1,2\}$, and $\rho\in\{0,0.3,0.6,0.9\}$ under the same conditions. At $P_D=0.99$, the saving of an orthogonal code ranges from 5.8 to 12.7~dB relative to the single-channel radar and from 0.2 to 2.6~dB relative to the best rank-one scheme. At $P_D=0.9$, the ranges are 0.8 to 6.8~dB and $-0.5$ to 1.1~dB. A rank-one scheme is thus slightly better in six of the 48 cases, all with $\rho=0.9$, for which one signal eigenvalue is small. This is consistent with the asymptotic nature of \eqref{eq:loss}.

\subsection{Accuracy of the Asymptotic Analysis}
Fig.~\ref{fig:asym} compares the exact conditional Helstrom limit of the Alamouti radar with Theorem~\ref{thm:div} and with \eqref{eq:refined}. The asymptote is within 10\% of the exact value from 20~dB onward for $N_B=0$ and within 6.1\% from 30~dB onward for $N_B=1$. For $N_B=0.1$, the logarithmic factor converges slowly, and the asymptote underestimates the error by a factor of 1.5 even at 50~dB. Between 0 and 50~dB, the refined approximation \eqref{eq:refined} deviates from the exact value by at most 16\% for $N_B=0.1$ and 35\% for $N_B=1$. The ratio $P_e^{T}/P_e^\star$ of Proposition~\ref{prop:count} is at most 1.27 for $N_B=0.1$ and 1.18 for $N_B=1$.

\subsection{Measurement Gain Over Heterodyne Reception}\label{sec:gain}
\begin{figure}[t]
\centering
\includegraphics[width=0.87\columnwidth]{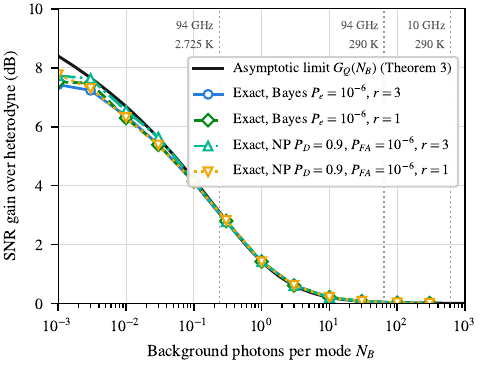}
\caption{SNR gain of photon counting over heterodyne reception for the same illumination. Vertical lines mark three ideal backgrounds of Table~\ref{tab:regimes}. The exact Bayes gain for $r=3$ is omitted at $N_B=300$, where the lattice in \eqref{eq:finite} becomes too large. NP denotes Neyman--Pearson.}
\label{fig:gain}
\end{figure}

Fig.~\ref{fig:gain} shows the SNR gain of photon counting over heterodyne reception. The Bayes gains at $P_e=10^{-6}$ compare the conditional Helstrom limit with the optimal heterodyne receiver. The Neyman--Pearson gains at $P_D=0.9$ and $P_{FA}=10^{-6}$ compare the total-count receiver with the heterodyne energy detector, neither of which requires the eigenvectors of $\bm\Sigma$. The exact gains lie between 4.10 and 4.18~dB at $N_B=0.1$, where $G_Q=4.21$~dB, and between 1.41 and 1.42~dB at $N_B=1$, where $G_Q=1.42$~dB. At $N_B=10^{-3}$, they lie between 7.4 and 7.8~dB, below $G_Q=8.4$~dB, because the error probabilities considered are not yet asymptotic. For $N_B\ge0.1$, the gains for $r=1$ and $r=3$ differ by less than 0.1~dB. Within the model, the gain is only 0.004~dB at 10~GHz and 290~K and reaches several decibels only when $N_B\ll1$.

\subsection{Orientation and Code Analysis}
\begin{figure}[t]
\centering
\includegraphics[width=\columnwidth]{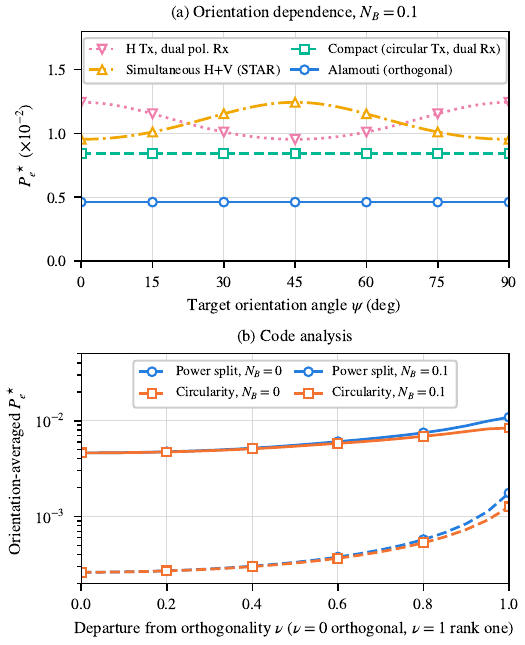}
\caption{Orientation and code dependence at $\NR=15$~dB. (a) Conditional Helstrom limit versus target orientation for $N_B=0.1$. (b) Orientation average of the conditional Helstrom limit versus departure from orthogonality.}
\label{fig:design}
\end{figure}

Fig.~\ref{fig:design}(a) shows the conditional Helstrom limit against the target orientation. The errors of H transmission with dual reception and of STAR oscillate between $9.5\times10^{-3}$ and $1.24\times10^{-2}$ in opposite phase, because a rotation by $45^\circ$ maps one scheme onto the other. The compact scheme is orientation invariant but has order two and an error of $8.4\times10^{-3}$. The Alamouti code is orientation invariant with the lowest error, $4.6\times10^{-3}$.

Fig.~\ref{fig:design}(b) shows the orientation average $\E_\psi[P_e^\star]$ as the code departs from orthogonality through an unequal power split $\bm P=E\,\mathrm{diag}(c,1-c)$ with $c=(1+\nu)/2$ or through a circular correlation $\bm P=\frac E2(\bm I_2+j\nu\bm J)$, where $\bm J$ is the $90^\circ$ rotation. For $N_B>0$, this average is a lower bound on the optimum error with an unknown orientation. Along both paths, it increases monotonically from its minimum at $\nu=0$. Theorem~\ref{thm:code} proves that this minimum is global for $N_B=0$, whereas for $N_B=0.1$ it is a numerical observation. At $\nu=0.5$, the error ratios are 1.27 and 1.25 for $N_B=0$ and 1.20 and 1.17 for $N_B=0.1$, compared with the asymptotic value of $4/3$ from \eqref{eq:loss}.

\subsection{Scope and Limitations}
Within the stated model, photon counting rather than heterodyne reception is the relevant measurement benchmark for coherent-state illumination at moderate or small $N_B$. The analysis does not establish that coherent states are the best classical transmitter, and it does not address entangled transmitters. Further limitations apply. First, the Gaussian reduction requires a zero-mean circular Gaussian scattering vector. For other targets with a uniformly distributed overall phase, the hypotheses still commute, but eigenmode photon counting need not be optimal. Second, for Swerling~II targets, $\bm\Sigma$ becomes block diagonal over the pulses, time diversity appears even with one polarization, and the present code analysis does not apply. Third, correlated polarimetric clutter \cite{Novak1989,Novak1993} replaces $N_B\bm I_K$ by a nonwhite correlation matrix, and the two states then commute only if the clutter and signal covariances share eigenvectors. Fourth, $N_B$ is assumed to be known and equal in all modes, and the false-alarm rate of the total-count receiver is not constant with respect to an uncertain $N_B$. Finally, reception and detection are ideal, so the results are bounds and not a prediction of operational performance.

\section{Conclusion}
This article derived the quantum-limited detection performance of a polarimetric radar that illuminates a zero-mean Gaussian target with coherent states in isotropic thermal background. For known target covariance, orientation, and interpulse phases, eigenmode photon counting attains the Helstrom limit with exact finite error expressions. When the signal spectrum does not depend on an unknown orientation or phase, a total-count receiver approaches the same limit asymptotically. The diversity order equals the rank of the signal covariance and is at most three for reciprocal monostatic targets. Any full-rank code attains the available diversity, and orthogonal codes are asymptotically optimal for full-rank target covariances. The asymptotic gain of photon counting over optimal heterodyne reception depends only on the background.
For the primary covariance and $N_B=0.1$, polarization diversity saved 10.6~dB relative to single-channel detection at $P_D=0.99$, and photon counting saved 4.2~dB relative to optimal heterodyne reception at $P_D=0.9$, both at $P_{FA}=10^{-6}$. These savings have different origins and depend on the target covariance and the operating point. The finite-SNR optimality of orthogonal codes for positive background remains open.

\section*{Acknowledgment}
Claude (Anthropic), an artificial intelligence system, was used to edit all sections, to revise the statements and proofs in Section~II, and to revise the simulation code, the figures, and the numerical results in Section~III.

\end{document}